\documentclass[aps,pre,twocolumn,superscriptaddress]{revtex4-2}
\usepackage{graphicx}
\usepackage{xcolor}
\usepackage{dcolumn}
\usepackage{bm}
\usepackage{amsmath}
\usepackage{amssymb}

\usepackage[utf8]{inputenc}
\usepackage[T1]{fontenc}
\usepackage{mathptmx}
\usepackage{etoolbox}

\makeatletter
\def\@email#1#2{%
 \endgroup
 \patchcmd{\titleblock@produce}
  {\frontmatter@RRAPformat}
  {\frontmatter@RRAPformat{\produce@RRAP{*#1\href{mailto:#2}{#2}}}\frontmatter@RRAPformat}
  {}{}
}%
\makeatother

\begin{document}

\title{Interplay between wave propagation and local structures in active antiferromagnetic Potts models}

\author{Hiroshi Noguchi}
\email{noguchi@issp.u-tokyo.ac.jp}
\affiliation{Institute for Solid State Physics, University of Tokyo, Kashiwa, Chiba 277-8581, Japan}
\date{\today}

\begin{abstract}
Wave propagation can be observed on structured surfaces.
In this study, we investigated the effects of local structures on wave formation using Monte Carlo simulations of active antiferromagnetic Potts models.
In liquid and frustrated antiferromagnetic states,
three-phase spiral waves form at a high driving energy for cyclic state flipping, as in three-state active ferromagnetic Potts models.
However, in a six-state diagonal antiferromagnetic Potts model  on a square lattice,
the checkerboard crystalline order disrupts the spiral shape of the waves,
and grain boundaries pin the propagating waves.
Conversely, in a nine-state antiferromagnetic Potts model on a triangular lattice,
three-state crystals are disrupted by wave propagation.
Thus, the local structure modifies the wave pattern in the former case, whereas the waves modify the local structure in the latter case.
Moreover, the presence of checkerboard crystalline order changes the transition between single-phase dominance and  two-phase coexistence from second to first order.
\end{abstract}

\maketitle

\section{Introduction}

Wave propagation and temporal oscillations are observed in various nonequilibrium systems~\cite{nico77,hake04,mikh94,kura84,murr03,nogu24c,beta17,bail22}.
Waves play roles in biological signal transduction and processes such as neuronal electrical signaling, muscle contraction, cell migration, and differentiation~\cite{beta17,bail22,cher08,devr17,dene18}.
Waves can propagate in inhomogeneous media, in which impurities may initiate or suppress wave propagation.
In the Belousov--Zhabotinsky reaction,
impurities, such as dust and gas bubbles, can act as pacemakers to initiate target waves~\cite{mikh06}.
Chemical waves associated with reactions, such as NO$_2$ reduction and CO oxidation,
have been experimentally observed on catalytic surfaces such as palladium and ruthenium~\cite{ertl08,bar94,goro94,scha02,barr20}.
Reactant binding and reaction rates depend on surface orientations and defects~\cite{jin21,hsia26,zhan26}.
Thus, surface structures can modify wave propagation.
In these systems, the positions of impurities and defects are typically fixed.
In this study, we consider the spontaneous formation of defects in crystal phases under nonequilibrium conditions.
We investigate the interplay between local structures and spatiotemporal patterns using active antiferromagnetic Potts models.

\begin{figure}[]
\includegraphics[]{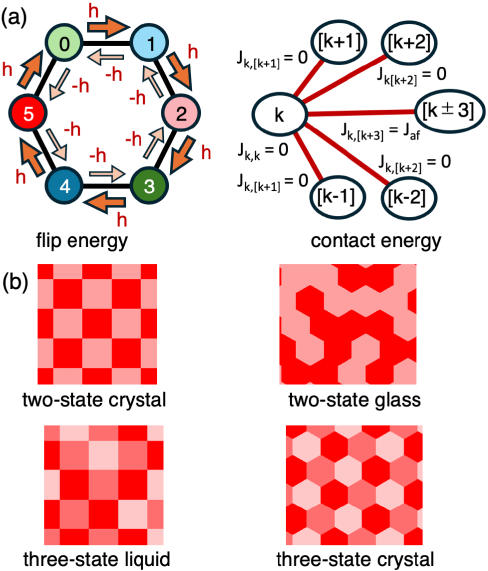}
\caption{
Antiferromagnetic active Potts models.
(a) Schematic of a six-state Potts model with diagonal antiferromagnetic interactions.
Diagonally opposite states (e.g., $s=2$ and $5$, shown in light and dark red, respectively)
interact attractively with a contact energy of $-J_{\mathrm{af}}$.
(b) Local structures formed by  attractive antiferromagnetic interactions between sites of different shades in the same color.
Upper panel: two-state crystal and glass states on square and triangular lattices, respectively.s
Lower panel: three-state liquid and crystal on square and triangular lattices, respectively.
}
\label{fig:cart}
\end{figure}

Magnetic interactions can give rise to various types of spin configurations, including crystal, liquid, and frustrated states~\cite{rami94,sava17,bai24,ditz80,gres81}.
In particular, antiferromagnetism can induce rich phase behavior.
A spin-$1/2$ antiferromagnet exhibits a two-state checkerboard crystal [the top-left panel in Fig.~\ref{fig:cart}(b)] on a square lattice and a frustrated glass on a triangular lattice [the top-right panel in Fig.~\ref{fig:cart}(b)]~\cite{rami94,mats87,ma16}. 
In contrast, a three-state antiferromagnetic Potts model exhibits
a three-state crystal on the triangular lattice [the bottom-right panel in Fig.~\ref{fig:cart}(b)]~\cite{kapc19},
whereas it has multiple ground states on the square lattice [the bottom-left panel in Fig.~\ref{fig:cart}(b)], resulting in a spin-liquid state~\cite{sava17,bai19,yan24}.
We examine the dynamics of these two types of crystal phases, in comparison with those of liquid and glass phases.

We introduce nonequilibrium activity into Potts models through cyclic state flipping, as shown in Fig.~\ref{fig:cart}(a).
These active (or nonequilibrium) Potts models have been extensively studied with ferromagnetic interactions~\cite{nogu24a,nogu24b,nogu25,nogu25a,nogu25b,nogu26a,nogu26b,nogu26c,nogu26d,tate27,avni25,avni25a} and under global coupling~\cite{herp18,ptas25}, whereas, to our knowledge, no studies have been reported for antiferromagnetic interactions.
The spatial setups (square or triangular lattices~\cite{nogu26b,nogu26c,tate27} and off-lattice meshless membranes~\cite{nogu25a}) do not qualitatively change dynamic behavior in the absence of local crystalline structures.
However, Potts models with a factorized number of states can exhibit the spatiotemporal patterns with factorized symmetry (e.g., $6=3\times 2$)~\cite{nogu25b,nogu26c}, and membrane deformation can induce blinking domains and ballistic motion of biphasic domains~\cite{nogu25a,nogu26d}.
The scaling exponents of second-order transitions have been studied for global oscillations in the four-state active vector-Potts model (also known as the nonreciprocal Ising model and active clock model)~\cite{avni25,avni25a} and for the factorized symmetry modes in six-state Potts models~\cite{nogu25b}.
Since these models consistently incorporate thermal noise to  satisfy the local equilibrium condition, they allow for nucleation and can sustain spatiotemporal patterns in the long-term limit.
Cyclic state flips are also employed in lattice Lotka--Volterra models~\cite{szol14,dobr18}, but their dynamic patterns have finite lifetimes owing to eventual species extinction.

The models and methods are described in Sec.~\ref{sec:model}.
The simulation results are presented and discussed in  Sec.~\ref{sec:results}.
The equilibrium phase behavior is briefly described in Sec.~\ref{sec:eq}.
The dynamic modes and phase diagrams in the absence of crystalline structures are presented in Sec.~\ref{sec:rev}.
The wave modes in the presence of two- and three-state crystals are examined in Secs.~\ref{sec:c2} and \ref{sec:c3}, respectively.
The transitions between single-phase dominance and two-phase coexistence are investigated in Sec.~\ref{sec:d2}.
Finally, a summary is presented in Sec.~\ref{sec:sum}.

\section{Models and Methods}\label{sec:model}

\begin{figure}[]
\includegraphics[]{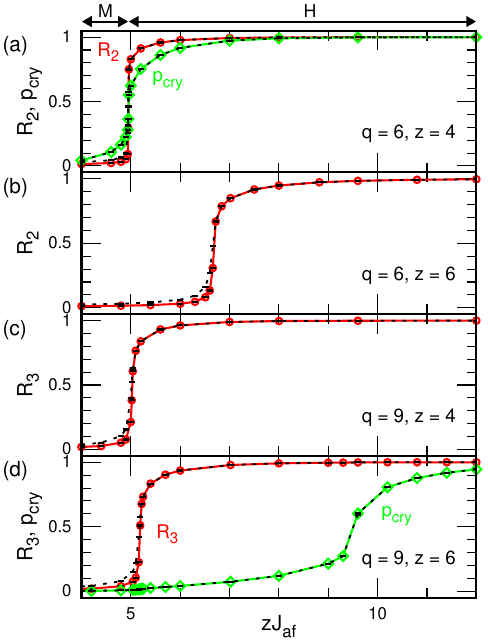}
\caption{Dependence on the normalized contact energy $zJ_{\mathrm{af}}$ in three-phase antiferromagnetic Potts models in thermal equilibrium ($h=0$).
  (a) $q=6$ and $z=4$. (b) $q=6$ and $z=6$. (c) $q=9$ and $z=4$. (d) $q=9$ and $z=6$.
  The red circles and green diamonds represent the order parameter ($R_2$ or $R_3$) and the fraction $p_{\mathrm{cry}}$ of crystalline sites, respectively.
The solid and dashed lines represent the data for $L=128$ and $64$, respectively.
  The double-headed arrows at the top indicate the ranges of the mixing (M) and homogeneous (H) phases for $q=6$ and $z=4$.
}
\label{fig:m0q4}
\end{figure}

In a $q$-state Potts model, each site takes one of the $q$ states ($s\in [0,q-1]$).
Nearest-neighbor sites ($i$ and $i'$) interact with a contact energy $J_{s_i,s_{i'}}$ as in equilibrium Potts models~\cite{wu82,pott52}.
The interaction energy $H_{\mathrm{int}}$ is given by
\begin{eqnarray}
\label{eq:hint}
H_{\mathrm{int}} &=& \frac{1}{2}\sum_{i} H_i, \\
H_i &=&  - \sum_{\mathrm{nb}_i} J_{s_i,s_{i'}},
\end{eqnarray}
where the summation $\sum_{\mathrm{nb}_i}$  runs over the nearest neighbors $i'$ of site $i$.
The number of nearest neighbors is $z=4$ and $6$ for square and triangular lattices, respectively.
In equilibrium systems, each state may additionally possess self-energy $\varepsilon_s$,
and the ratio of the forward to backward flip rates for a single-site flip from $s$ to $s'$ is given by $\exp(-\Delta H_{s_is'_i})$, where $\Delta H_{s_is'_i} = \Delta H_{\mathrm{int}} - h_{s,s'}$ is the energy difference between the two states and 
$h_{s,s'} = \varepsilon_s - \varepsilon_s'$ is the flip energy.
Throughout this paper, the thermal energy $k_{\mathrm{B}}T$ is set to unity.
At equilibrium, the sum of flip energies over a complete  cycle vanishes; 
thus, $\sum_k h_{k,[k+1]}=0$, where $[k']$ is $k' \bmod q$.
Following our previous study~\cite{nogu24a},
we allow for nonzero cyclic sums while maintaining $h_{ss'}=-h_{s's}$.
Consequently, global detailed balance is broken, although the local balance condition holds for individual flips between neighboring states.
For three-state cycles, these directional flips correspond to a rock--paper--scissors relationship.
These types of dynamics can be realized in reactions on a catalytic surface~\cite{ertl08,bar94,goro94,barr20,zein22} and in molecular transport across membranes~\cite{tabe03,miel20,holl21,naka18}.

\begin{figure}[tbh]
\includegraphics[]{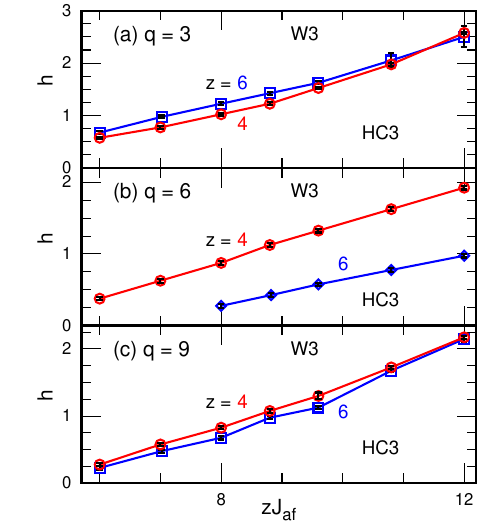}
\caption{
  Phase boundaries between the HC3 and W3 modes on square ($z=4$) and triangular ($z=6$) lattices at $L=128$.
  (a) $q=3$. (b) $q=6$ with the attractive interactions between diagonally opposite states ($s=k$ and $[k+3]$). (c) $q=9$ with the attractive interactions between states $s=k$ and $[k\pm 3]$.
  The W3 and HC3 modes predominantly appear above and below the lines, respectively.
}
\label{fig:bdq369}
\end{figure}

In this study, we simulate the $q$-state Potts models in two-dimensional space using the Monte Carlo (MC) method.
For square and triangular lattices, square and rhombic simulation boxes with a side length of $L$ are employed, respectively, under periodic boundary conditions. 
The total number of sites is $N=L^2$.
We primarily use $L=128$.
Snapshots on a triangular lattice are displayed in a rectangular box of $L \times \sqrt{3}L/2$.
The state flips are allowed only between adjacent states ($s=k \to [k\pm 1]$), and the forward flipping energy is uniform as $h_{k,[k+1]}=h$.

In previous equilibrium studies~\cite{wang89,jaco06}, the standard Potts interaction, $H_i = - \sum_{\mathrm{nb}_i} J_0\delta(s_i,s_i')$, was typically employed in antiferromagnetic Potts models. Here, we consider more general, cyclically symmetric interactions, for which all $q$ states are equivalent.
The contact energy $J_{k,k'}$ depends on the distance $j$ ($\in [0,\lfloor q/2 \rfloor$) along the cyclic sequence of states, where $j=\min([k-k'],[k'-k])$.
We examine the following four types of antiferromagnetic models.\\
(i) Six-state diagonal antiferromagnetic model [Fig.~\ref{fig:cart}(a)]:
$J_{k,k'}= J_{\mathrm{af}}\delta(k,[k'+3])$.\\
(ii) Nine-state antiferromagnetic model:
$J_{k,k'}= J_{\mathrm{af}}\{\delta(k,[k'+3])+\delta(k,[k'-3]\}$.\\
(iii) Four-state diagonal antiferromagnetic model:
$J_{k,k'}= J_{\mathrm{af}}\delta(k,[k'+2])$.\\
(iv) Six-state alternative antiferromagnetic model:
$J_{k,k'}= J_{\mathrm{af}}\{\delta(k,[k'+2])+\delta(k,[k'-2]\}$.\\
In the first and third models,
two-state checkerboard crystals and frustrated glass states consisting of diagonally paired states [(i) $s=0, 3$; $s=1, 4$; or $s=2, 5$ and (iii) $s=0, 2$ or $s=1, 3$] are formed on square and triangular lattices, respectively, at high $J_{\mathrm{af}}$ and $h=0$ [upper panels in Fig.~\ref{fig:cart}(b)].
 In the second and fourth models,
 spin liquid states and three-state crystals consisting of triplets of states [(ii) $s=0, 3, 6$; $s=1, 4, 7$; or $s=2, 5, 8$ and (iv) $s=0, 2, 4$ or $s=1, 3, 5$] are formed on square and triangular lattices, respectively, at high $J_{\mathrm{af}}$ and $h=0$ [lower panels in Fig.~\ref{fig:cart}(b)].
 On the square lattice, any two of the three states can form checkerboard crystals as a ground state.
 More generally, any configuration of the three states, in which  no two nearest-neighbor sites are in the same state, is also a ground state.
Hence, these ground-state configurations are connected by energy-preserving changes of individual site states,  in contrast to those in the frustrated glass [compare bottom-left and top-right panels in Fig.~\ref{fig:cart}(b)].
At high $J_{\mathrm{af}}$ and $h=0$,
 the first two models exhibit three equally stable phases, each comprising (i) two or (ii) three states,
 whereas the last two models exhibit two equally stable phases, each comprising (iii) two or (iv) three states.

\begin{figure}[tbh]
\includegraphics[]{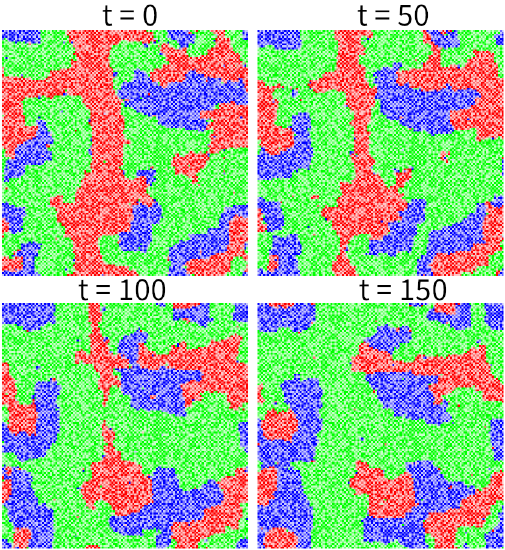}
\caption{Sequential snapshots of spiral waves in a nine-state antiferromagnetic Potts model at $z=4$, $zJ_{\mathrm{af}}=9.6$, $h=1.5$, and $L=128$.
  The green, blue, and red squares represent the three phases ($s=0, 3, 6$; $s=1, 4, 7$; and $s=2, 5, 8$), respectively.
 Within each phase, states with lower state numbers are shown in lighter shades.
}
\label{fig:snapq9z4}
\end{figure}

In the MC simulations,
a site and flip direction are randomly selected, and
the proposed flip to the selected state is accepted according to the Metropolis MC algorithm,  with an acceptance probability of $p_{s_is'_i}=\min[1, \exp(-\Delta H_{s_is'_i})]$.
Such a flip is attempted $N$ times per MC step, which defines our unit of time.
We previously verified that the choice between the Metropolis and Glauber schemes for the MC update has only minor effects on the dynamic behavior~\cite{nogu24a,nogu26b}.
Statistical errors are estimated from three or more independent runs.

We identify the crystalline, grain-boundary, and domain-boundary sites
and visualize them in violet, spring green, and light yellow, respectively, as shown in Fig.~S1 of the Supplemental Material~\cite{SI}.
The three-phase contact points are indicated by black dots.
A site is classified as crystal if
its nearest $z$ neighbors are occupied by the antiferromagnetic pairs (i.e., $H_i=-zJ_{\mathrm{af}}$). 
Details of the site classification are provided in Sec.~S1 of the Supplemental Material~\cite{SI}.

\begin{figure*}[tbh]
\includegraphics[]{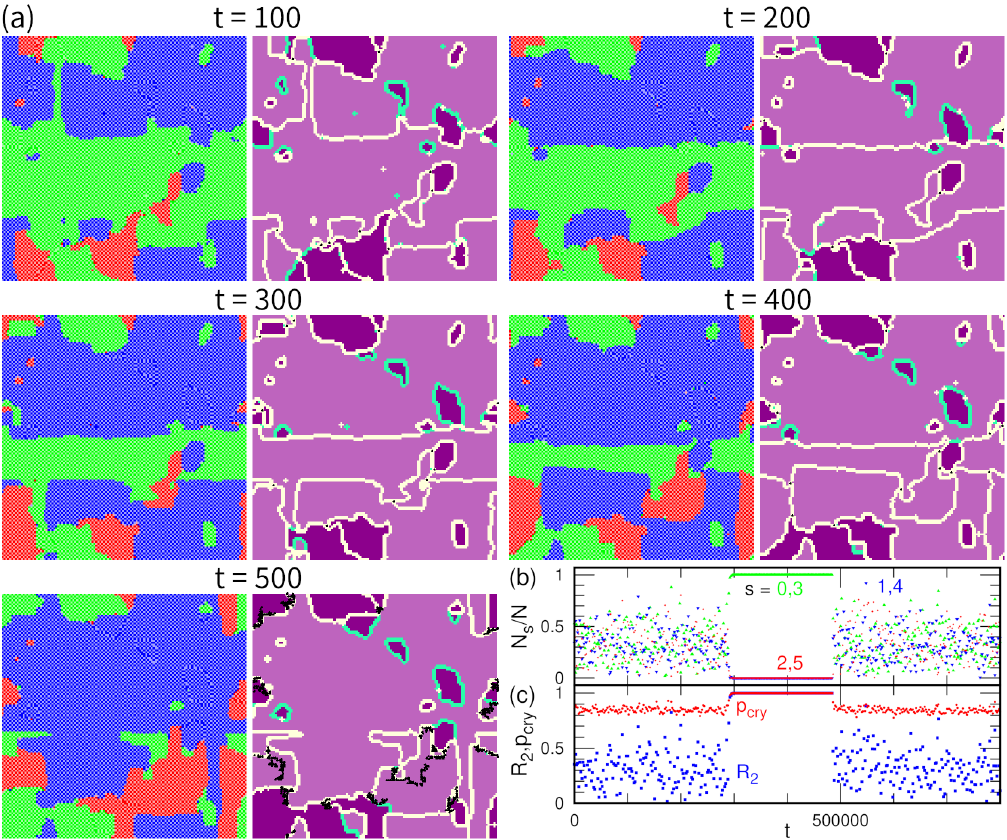}
\caption{Time evolution of a six-state diagonal antiferromagnetic Potts model at $z=4$, $zJ_{\mathrm{af}}=12$, $h=1.9$, and $L=128$.
The  HC3 and  W3 modes coexist temporally.
(a) Sequential snapshots in the W3 mode.
  The spin states and local structures at each time are shown in the left and right panels, respectively.
  In the left panels, the green, blue, and red squares represent the three phases comprising pairs of diagonally opposite states ($s=0$ or $3$; $s=1$ or $4$; and $s=2$ or $5$), respectively,
  with lower-numbered states shown in lighter shades.
  In the right panels, the spring green, light yellow, and violet squares represent the grain-boundary, domain-boundary, and crystalline sites, respectively.
  The crystalline sites with different energetically degenerate structures are shown in different shades.
  In the upper four right-hand panels, the black dots indicate the positions of the three-phase contact points at each time.
  In the bottom-right panel, the black dots trace the trajectories of these contact points from $t=100$ to $500$.
  (b) Number densities of the three phases ($N_s/N$).
  The green up-pointing triangles, blue down-pointing triangles, and red diamonds represent the three diagonal states ($s=0$ or $3$, $s=1$ or $4$, and $s=2$ or $5$), respectively.
  (c) Order parameter $R_2$ and fraction $p_{\mathrm{cry}}$ of crystalline sites.
  The blue squares and red dots represent $R_2$ and  $p_{\mathrm{cry}}$, respectively.
}
\label{fig:q6m19dn3}
\end{figure*}

\section{Results and Discussion}\label{sec:results}

\subsection{Phase behavior in Equilibrium}\label{sec:eq}

Before describing the nonequilibrium dynamics, we briefly explain phase behavior in thermal equilibrium ($h=0$).
At high antiferromagnetic contact energy $J_{\mathrm{af}}$,
a phase comprising two or three states is formed,
whereas all $q$ states are randomly mixed at low $J_{\mathrm{af}}$.
We refer to these phases as homogeneous (H) and mixing (M) phases, respectively,
following the terminology used in ferromagnetic active Potts models~\cite{nogu24a,nogu25b}.
At $J_{\mathrm{af}}\gg 1$,
perfect crystalline structures are formed
on square and triangular lattices for the H phases comprising two and three states, respectively [Fig.~\ref{fig:cart}(b)].

The transitions between the M and H phases are characterized by the order parameter $R_n$ for the phases comprising $n$ states.
$R_n$ is defined as
\begin{eqnarray}
  R_n &=& \langle s_n \rangle, \\
   s_n  &=&\frac{1}{N}\bigg|\sum_j^N \exp\Big(\frac{2n\pi{\mathrm{i}}s_j}{q}\Big)\bigg|,
\end{eqnarray}
where $\langle ... \rangle$ is the time average in the steady state.
For the H phases comprising two and three states, $R_2$ and $R_3$ are used as order parameters, respectively.
To characterize crystalline ordering, we calculate the fraction $p_{\mathrm{cry}}$ of the crystalline sites.
The H--M transitions are second order in all antiferromagnetic models considered here, as shown in Figs.~\ref{fig:m0q4} and S2.
The formation of crystalline structures is accompanied by the H--M transition for the two-state crystals [Figs.~\ref{fig:m0q4}(a) and S2(a)], whereas for three-state crystals, crystalline structures form at higher values of $J_{\mathrm{af}}$ than those at the H--M transition [Figs.~\ref{fig:m0q4}(d) and S2(d)].

At the transitions to the liquid H phases,
the number of mixed states decreases from $q$ to $q/3$ [Figs.~\ref{fig:m0q4}(c),(d) and S2(c),(d)].
Hence, the transitions to the two- and three-phase states at $q=6$ and $9$ are expected to belong to the Ising and three-state Potts universality classes, respectively.
In the other four cases, the scaling behavior may be modified by the formation of crystalline and glass structures.
The M--H transition occurs at $zJ_{\mathrm{af,c}} \simeq 5$ for the liquid and crystalline H phases, whereas it occurs at higher $zJ_{\mathrm{af}}$ for the glassy H phases ($zJ_{\mathrm{af,c}}=5.8\pm 0.1$ at $q=4$ and $zJ_{\mathrm{af,c}}=7.42\pm 0.01$ at $q=6$) [Figs.~\ref{fig:m0q4}(b) and S2(b)].
Hence, we use $zJ_{\mathrm{af}}$ as the normalized contact energy.
We examine the nonequilibrium pattern formation in the regime $zJ_{\mathrm{af}}>zJ_{\mathrm{af,c}}$,
where the H phases are formed at $h\to 0$.

\subsection{Three-phase dynamics in the absence of crystalline structures}\label{sec:rev}

The three-state ferromagnetic Potts model exhibits the homogeneous cycling (HC3) and wave (W3) modes at low and high $h$, respectively~\cite{nogu24a,nogu24b,tate27}.
In the HC3 mode, the entire lattice is dominantly occupied by a single state for most of the time, and the dominant state changes cyclically through nucleation and growth, in the sequence $s=0\to 1 \to 2 \to 0$.
In the W3 mode, the boundary between the $s=k$ and $[k+1]$ domains moves toward the $s=k$ domain, causing the $s=[k+1]$ domain to expand.
Spiral waves develop from three-state contact points.
On a square lattice,
the domain boundaries preferentially align along horizontal and vertical directions [$(x,y)=(0,1)$ and $(1,0)$], resulting in slightly rectangular spiral waves,
whereas the spiral waves are more circular on a triangular lattice [compare two snapshots in Fig.~S3(a)].

\begin{figure}[tbh]
\includegraphics[]{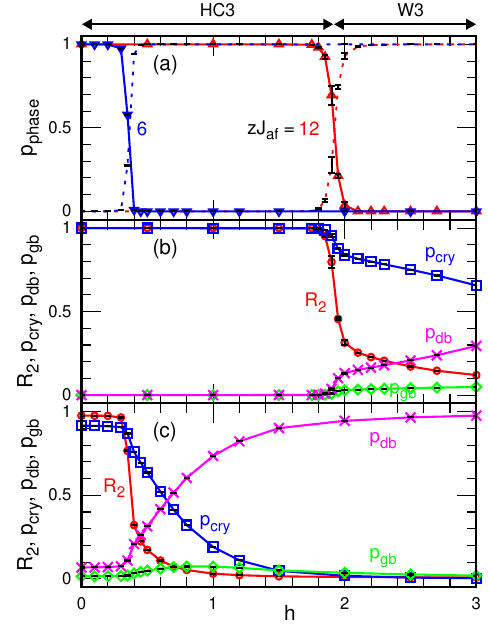}
\caption{
  Six-state diagonal antiferromagnetic Potts model on a square ($z=4$) lattice at $L=128$.
  (a) Phase fractions $p_{\mathrm{phase}}$ at $zJ_{\mathrm{af}}=6$ and $12$.
  The solid and dashed lines represent the time fractions of the single-phase dominant state
  and three-phase coexistence, respectively.
  The double-headed arrows at the top indicate the ranges of the dynamic modes at $zJ_{\mathrm{af}}=12$.
  (b), (c) Order parameter $R_2$ and fractions of different types of sites at (b) $zJ_{\mathrm{af}}=12$ and (c)  $zJ_{\mathrm{af}}=6$.
  The red circles connected by lines represent $R_2$.
  The blue squares, green diamonds, and magenta crosses represent the fractions of crystalline ($p_{\mathrm {cry}}$), grain boundary ($p_{\mathrm {gb}}$), and domain boundary ($p_{\mathrm {db}}$) sites, respectively.
}
\label{fig:q6z4}
\end{figure}

\begin{figure*}[tbh]
\includegraphics[]{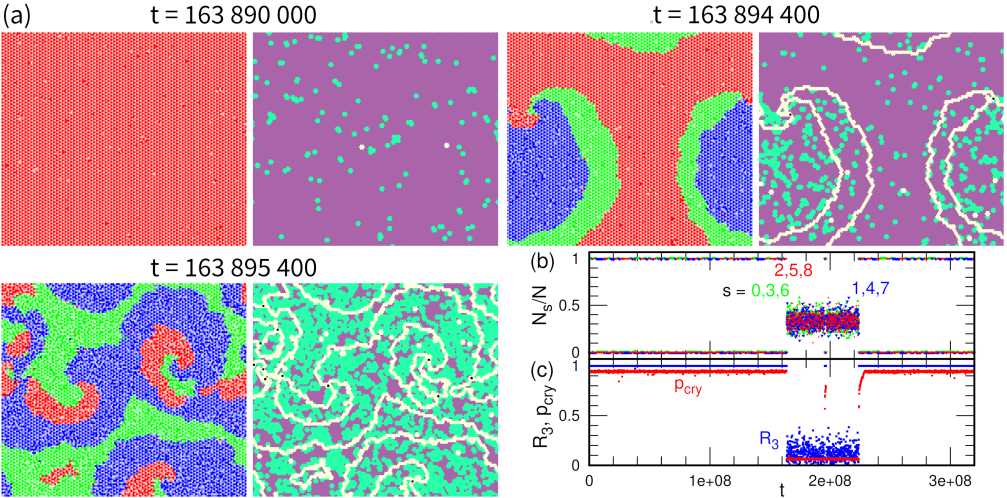}
\caption{Time evolution of a nine-state antiferromagnetic Potts model at $z=6$, $zJ_{\mathrm{af}}=12$, $h=2.1$, and $L=128$.
The  HC3 and  W3 modes coexist temporally.
  (a) Sequential snapshots of wave formation.
  The spin states and local structures at each time are shown in the left and right panels, respectively.
  In the left panels, the green, blue, and red hexagons represent the $s=0, 3, 6$; $s=1, 4, 7$; and $s=2, 5, 8$ sites, respectively,
 with lower-numbered states shown in lighter shades.
  In the right panels,  the spring green, light yellow, and violet hexagons represent the grain-boundary, domain-boundary, and crystalline sites, respectively. The black dots indicate the three-phase contact points.
  (b) Number densities of the three phases ($N_s/N$).
  The green up-pointing triangles, blue down-pointing triangles, and red diamonds represent the three phases ($s=0, 3, 6$; $s=1, 4, 7$; and $s=2, 5, 8$), respectively.
  (c) Order parameter $R_3$ and fraction $p_{\mathrm{cry}}$ of crystalline sites.
  The blue squares and red dots represent $R_3$ and  $p_{\mathrm{cry}}$, respectively.
}
\label{fig:q9m21dn2}
\end{figure*}

In intermediate $h$, the two modes coexist temporally, and the fraction of time spent in the W3 mode increases with increasing $h$.
The relative prevalence of these modes can be quantified using the time fractions $p_{\mathrm{phase}}$
of single-phase dominance and three-phase coexistence, as shown in Fig.~S3(b).
We consider $n$ phases to coexist spatially when $n$ states satisfy $N_s/N>0.05$,
and a single phase to dominate when $N_s/N>0.95$, where $N_s$ is the number of sites in state $s$.
Note that,  in antiferromagnetic models, numbers of sites in the states belonging to the same antiferromagnetic phase are summed to calculate $p_{\mathrm{phase}}$ (e.g., $N_{s0}= N_0+N_3$ in the six-state diagonal model).
We identify the HC3 and W3 modes when the fractions of single-phase dominance and three-phase coexistence, respectively, are the largest among the $p_{\mathrm{phase}}$ values.
The transition points depend only weakly on the lattice type [see Figs.~\ref{fig:bdq369}(a) and S3(b)].

In all three-phase antiferromagnetic models,
the HC3 and W3 modes emerge at low and high $h$, respectively,
and the two modes coexist temporally at intermediate $h$ [see Fig.~\ref{fig:bdq369}(b) and (c)].
The transition points shift to lower $h$ with increasing system size [see Fig.~S4], as in the ferromagnetic Potts models~\cite{nogu24a}.
In the HC3 mode, the three phases, each comprising two or three states,  change cyclically
(e.g., $s=0, 3\to s=1, 4 \to s=2, 5 \to s=0, 3$ for $q=6$), as in the three-state ferromagnetic Potts model.
However, the wave patterns can modify crystalline structures or vice versa, depending on the type of crystal, as described in the following subsections (Secs.~\ref{sec:c2} and \ref{sec:c2}).
In contrast, no qualitative changes are observed for the liquid and glass H phases.
At high $h$, spiral waves are formed in a similar manner, as shown in Fig.~\ref{fig:snapq9z4} and Movie~S1  of the Supplemental Material~\cite{SI}.
The transition points for the glass phase are lower than those for the other H phases [Fig.~\ref{fig:bdq369}(b)].
However, this difference arises from the higher value of $zJ_{\mathrm{af,c}}$ at $h=0$, so that the difference is negligibly small when the transition points are plotted as a function of $z(J_{\mathrm{af,c}}-J_{\mathrm{af,c}})$.

\subsection{Three-phase dynamics in two-state crystals}\label{sec:c2}

In the six-state diagonal antiferromagnetic Potts model on a square lattice,
wave propagation is modified by the checkerboard crystalline structures at $zJ_{\mathrm{af}}=12$, as shown in Fig.~\ref{fig:q6m19dn3} and Movie~S2.
The domain boundaries are flat and propagate via kink-mediated state flips, analogous to the propagation of surface steps during crystal growth~\cite{sait96,poli00}.
Owing to this step-like growth mechanism, the domain boundaries exhibit a strong preference for  their directions,
and the waves do not rotate around three-phase contact points.
Consequently, spiral waves do not develop.
Interestingly, spiral waves do not form even at low $zJ_{\mathrm{af}}$,
although their domain boundaries exhibit large fluctuations (see Fig.~S5 for $zJ_{\mathrm{af}}=6$).
These results demonstrate that the suppression of spiral wave formation by the checkerboard crystalline structure is robust against  large thermal fluctuations.
 
In the crystal phase at thermal equilibrium, point defects are generated by thermal fluctuations,
and the defect density decreases with increasing $zJ_{\mathrm{af}}$.
Each diagonal pair of states has two energetically degenerate checkerboard crystalline structures,
since simultaneously flipping all sites to the other state of the pair leaves the contact energy unchanged [see the top-left of Fig.~\ref{fig:cart}(b)].
Starting from a random initial configuration,
the domains of these two structures are formed, and subsequently,
small circular domains slowly shrink and disappear.
Grain boundaries form around these small domains.

At high values of both $zJ_{\mathrm{af}}$ and $h$, the grain boundaries are formed in the W3 mode.
The grain boundaries, domain boundaries, and three-phase contact points are displayed in spring green, light yellow, and black, for the right panels of Fig.~\ref{fig:q6m19dn3}(a) and Movie~S2. 
When a wave reaches a grain boundary, its propagation is arrested by the pinning of the wavefront at the boundary.
Consequently, the grain boundary sites become domain boundary sites, as shown in Fig.~\ref{fig:q6m19dn3}(a) and Movie~S2.
Owing to this pinning, the three-phase contact points often move along these boundaries between the degenerate crystalline structures.

At low $zJ_{\mathrm{af}}$, 
most defects remain isolated rather than forming grain boundary loops, even in the crystal phase of the W3 mode,
so that the waves are not pinned, as shown in Fig.~S5(a).
This is due to the faster relaxation of grain boundary loops at lower $zJ_{\mathrm{af}}$.

In the W3 mode, with increasing $h$, the domain size decreases and the fraction $p_{\mathrm{db}}$ of domain-boundary sites increases, as in the three-state ferromagnetic Potts model (see Fig.~\ref{fig:q6z4}).
Meanwhile, the crystal fraction $p_{\mathrm{cry}}$ decreases, and the grain-boundary fraction $p_{\mathrm{gb}}$  increases slightly [see the blue and green curves in Fig.~\ref{fig:q6z4}(b) and (c)].
Hence, wave propagation increases the defect density within the crystal domains, but most of the sites retain their crystalline ordering.

During the transitions between the HC3 and W3 modes in the temporal coexistence regime, $p_{\mathrm{cry}}$ changes only slightly reflecting the formation of domain boundaries
(see Figs.~\ref{fig:q6m19dn3} and S5).
Therefore, the HC3--W3 transition only slightly modifies the crystal phase, whereas the crystalline structure suppresses the formation of spiral waves.
In addition, wave propagation is arrested by pinning at grain boundaries at high $zJ_{\mathrm{af}}$.

\subsection{Three-phase dynamics in three-state crystals}\label{sec:c3}

Three mutually attractive antiferromagnetic states form six  energetically degenerate crystalline structures on a triangular lattice,
since a site can be occupied by any of the three states, with two possible arrangements of the neighbor states for each choice [see the bottom-right of Fig.~\ref{fig:cart}(b)].
The energy cost of flipping a site to either of the other two constituent states is
 $3J_{\mathrm{af}}$ in a three-state crystal, which is smaller than that in a two-state crystal ($4J_{\mathrm{af}}$).
Hence, defects form more readily in three-state crystals than in two-state crystals. 

In contrast to the case of two-state crystals,
wave propagation disrupts the three-state crystalline structures in the nine-state antiferromagnetic Potts model at $zJ_{\mathrm{af}}=12$. The propagation of waves generates point defects, leading to the formation of a disordered phase.
Figure~\ref{fig:q9m21dn2}(a) and Movie~S3 show the onset of the W3 mode from the HC3 mode in the temporal coexistence regime:
a region with a high defect density appears after the passage of the first wave, and subsequently, crystal domains become fragmented into small pieces. The crystal fraction $p_{\mathrm{cry}}$ changes sharply at the transition [from $p_{\mathrm{cry}}\simeq 0.94$ to $0.06$ at $zJ_{\mathrm{af}}=12$ [see Fig.~\ref{fig:q9m21dn2}(c)].
Unlike in two-state crystals,  the spiral waves form in a manner similar to those in the three-state ferromagnetic Potts model [compare the bottom-left snapshot in Fig.~\ref{fig:q9m21dn2} and the right snapshot in Fig.~S3(a)].

\begin{figure}[]
\includegraphics[]{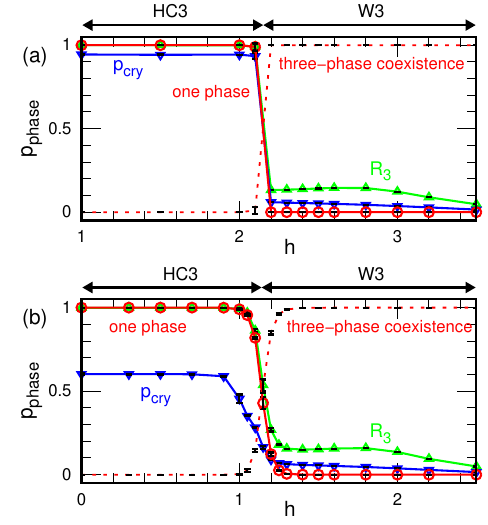}
\caption{
 Dependence on the flipping energy $h$ in a nine-state antiferromagnetic Potts model
  for (a) $zJ_{\mathrm{af}}=12$ and (b)  $zJ_{\mathrm{af}}=9.6$  at $z=6$ and $L=128$. 
  The solid and dashed red lines represent the time fractions $p_{\mathrm{phase}}$ of the single-phase dominant state
  and three-phase coexistence, respectively.
  The green and blue lines represent the order parameter $R_3$ and the fraction of crystalline sites $p_{\mathrm{cry}}$, respectively.
  The double-headed arrows at the top indicate the ranges of the HC3 and W3 modes.
}
\label{fig:q9z6}
\end{figure}

Figure~S6 and Movie~S4 show the transition from the W3 mode to the HC3 mode at $t\simeq 220~000~000$ in Fig.~\ref{fig:q9m21dn2}(b) and (c).
During the relaxation, the grain boundaries shrink and disappear, resulting in an increase in $p_{\mathrm{cry}}$. The grain boundaries temporarily form network and loop structures (see the last three snapshots in Fig.~S6).
During this relaxation period, the energy barrier for the nucleation of other phases is lower than in a defect-free crystal, so that the W3 mode reemerges more frequently [see the small peak with a maximum of $p_{\mathrm{cry}}\simeq 0.8$ at $t=196~000~000$  in Fig.~\ref{fig:q9m21dn2}(c)].
The transition between the crystal and disordered phases is also evident from the large change in $p_{\mathrm{cry}}$ accompanied by the HC3--W3 transition in Fig.~\ref{fig:q9z6}(a).
Therefore, spiral wave formation induces a transition in the local structure from a crystalline to a disordered state.

At lower $zJ_{\mathrm{af}}$, the defect density is higher even in the HC3 mode.
At $zJ_{\mathrm{af}}=9.6$, 
as $h$ increases, $p_{\mathrm{cry}}$ begins to decrease before the onset of the W3 mode
 [see Fig.~\ref{fig:q9z6}(b)]. Thus, the W3 mode coexists temporally with the HC3 mode, in which the disordered phases cyclically replace one another (see Fig.~S7).

\begin{figure}[]
\includegraphics[]{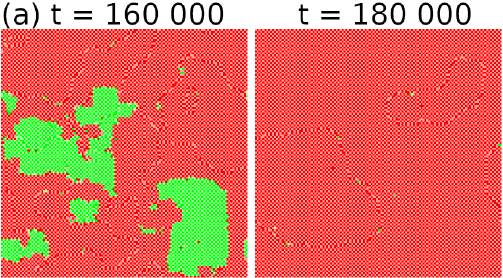}
\includegraphics[]{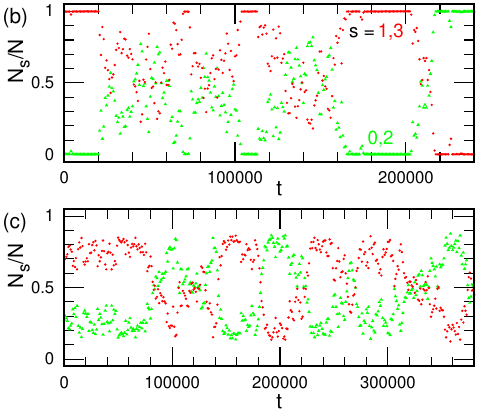}
\caption{Time evolution of a four-state antiferromagnetic Potts model at $zJ_{\mathrm{af}}=12$ and $L=128$.
  (a), (b) Temporal coexistence of the H2 mode (dominated by a single phase) and the M2 mode (with two coexisting phases) at $z=4$ and $h=3.1$.
  (c) Switching of the majority phase in the H2 mode near the transition point at $z=6$ and $h=3.125$.
  (a) Sequential snapshots. The M2 and H2 modes appear at $t=160~000$ and $t=180~000$, respectively.
  The light and dark green (red) squares represent the sites with $s=0$ and $2$ ($s=1$ and $3$), respectively.
  (b), (c) Number densities of the two phases ($N_s/N$).
  The red diamonds and green triangles represent the phases comprising odd-  and even-numbered states, respectively.
}
\label{fig:tq4}
\end{figure}

\begin{figure}[tbh]
\includegraphics[]{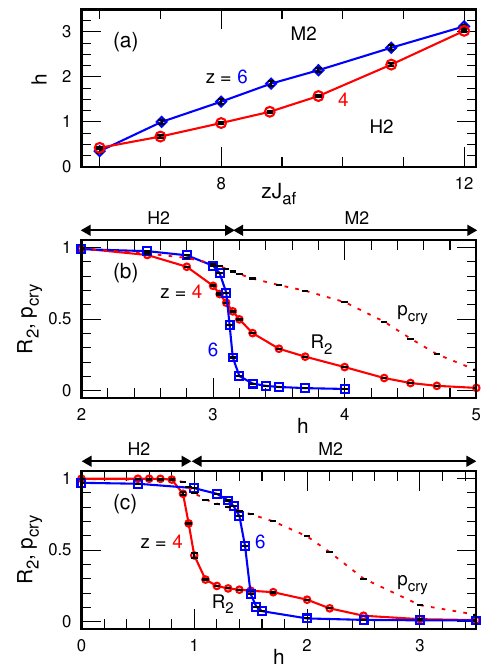}
\caption{
  Four-state antiferromagnetic Potts model on square and triangular lattices at $L=128$.
  (a) Phase boundaries between the H2 and M2 modes.
  (b), (c) Order parameter $R_2$ and fraction $p_{\mathrm{cry}}$ of crystalline sites
  at (b) $zJ_{\mathrm{af}}=12$ and (c)  $zJ_{\mathrm{af}}=8$.
  The red circles and blue squares represent $R_2$ for $z=4$ and $6$, respectively.
  The dashed lines represent $p_{\mathrm{cry}}$ for $z=4$.
The double-headed arrows at the top indicate the ranges of the H2 and M2 modes for $z=4$.
}
\label{fig:q4}
\end{figure}

\subsection{Two-phase dynamics}\label{sec:d2}

When there are two antiferromagnetic phases instead of three,
cyclic switching between phases does not occur.
At high $h$,
domains of the two phases coexist spatially,
but their boundaries do not propagate ballistically.
In the four-state diagonal and six-state alternative antiferromagnetic models,
the boundaries between the coexisting two phases exhibit
step-like shapes in the crystal states and large fluctuations in the disordered states, as shown in Figs.~\ref{fig:tq4}(a) and S8(a), respectively.
At low $h$, one of the two phases occupies almost the entire lattice.
These two modes are referred to as the M2 and H2 modes, respectively.

The transitions between these two modes occur at higher $h$ with increasing $zJ_{\mathrm{af}}$, as in the three-phase models [see Figs.~\ref{fig:q4}(a) and S8(b)].
However, the order of the transition depends on the local structures.
When the transition occurs in the liquid or glass phases ($\{q,z\}=\{4,6\}$ and $\{6,4\}$), it is second order;
the density difference between the two phases decreases as the transition point is approached from the H2 mode,
and the two densities become equal in the M2 mode [see Fig.~\ref{fig:tq4}(c)].
The transition points are determined from the peaks of the susceptibility $\chi_n=N(\langle {s_n}^2 \rangle - \langle s_n \rangle^2)$ associated with the order parameter $R_n$, where $n$ is the number of constituent states in each phase ($n=2$ or $3$).
The transition from the H2 mode in the three-state crystal is also second order,
since a large number of defects appear in the crystalline structure near the transition point. 
In contrast, the transition in the two-state crystal is discontinuous, and the two modes coexist temporally around the transition point [see Fig.~\ref{fig:tq4}(b)].
The crystalline structures are largely preserved across this transition [see Figs.~\ref{fig:tq4}(a) and \ref{fig:q4}(b) and (c)].
Therefore, the robustness of the crystalline structures can change the H2--M2 transition from continuous to discontinuous.
As $h$ increases further, crystalline order decreases, and domain-boundary fluctuations increase.

\section{Summary}\label{sec:sum}

We have studied the wave dynamics of three-phase antiferromagnetic systems and the nonequilibrium transitions of two- and three-phase antiferromagnetic systems using MC simulations of active Potts models.
The antiferromagnetic phases exhibit liquid, glass, and two types of crystalline structures,
depending on the number of antiferromagnetic states and the lattice type.
The dynamics of the liquid and glass phases are qualitatively similar to those in the three-state ferromagnetic active Potts model. Spiral waves form at high flipping energies.
However, the two-state checkerboard crystalline structure suppresses spiral wave formation, resulting in waves with flat fronts, and grain boundaries pin the waves, whereas the transition from the homogeneous cycling to the wave modes remains qualitatively unchanged.
In contrast, the three-state crystalline structure is disrupted by wave propagation,
allowing spiral waves to develop.
Thus, not only can crystalline structures change wave patterns, but
transitions between dynamic modes can also induce structural changes at the local level.

Here, we have considered crystals formed by antiferromagnetically interacting spins.
In general, the grain boundaries in atomic and molecular polycrystals, such as diamond and ice, have very long, nearly permanent lifetimes.
These grain boundaries may pin propagating waves, whereas the waves may have little effect on the local structures.
However, morphological changes in catalytic nanoparticles have been reported during surface chemical reactions~\cite{tang20,ghos22}, suggesting that surface step structures on catalysts can be modified by wave propagation.

Various types of mesoscale regular structures have been reported in soft matter systems.
Block polymers can self-assemble into various two- and three-dimensional structures~\cite{bate90,kim10,darl07}. 
Fluid membranes can form hexagonal arrangements of convex domains~\cite{gout21} as well as checkerboard and kagome-lattice arrangements of convex and concave domains~\cite{nogu23} through the competition between bending energy and surface tension.
These soft structures are deformable, allowing defects to be generated and removed by external fields and chemical reactions.
Organelles in living cells are also flexible and composed of proteins, lipids, and other biopolymers.
In these soft systems, local structures on nanometer or micrometer scales may modify wave propagation and vice versa, through the mechanism identified in this study or through other mechanisms.

\begin{acknowledgments}
The simulations were partially carried out at ISSP Supercomputer Center, University of Tokyo (ISSPkyodo-SC-2026-Ca-0075).
This work was supported by JSPS KAKENHI Grant Number JP24K06973. 
\end{acknowledgments}


%

\end{document}